\documentclass[a4paper,conference]{IEEEtran}
\usepackage{cite}
\usepackage{amsmath,amssymb,amsfonts}
\usepackage{algorithmic}
\usepackage{graphicx}
\usepackage{textcomp}
\usepackage{xcolor}
\usepackage{booktabs}
\usepackage{tikz}
\usetikzlibrary{arrows.meta,positioning,calc,backgrounds}
\usepackage[hidelinks]{hyperref}
\usepackage{url}

\makeatletter
\long\def\@makecaption#1#2{%
\ifx\@captype\@IEEEtablestring%
\footnotesize\bgroup\par\centering
\@IEEEtabletopskipstrut{\normalfont\footnotesize #1}\\
{\normalfont\footnotesize\scshape #2}
\par\addvspace{0.5\baselineskip}\egroup%
\@IEEEtablecaptionsepspace
\else
\@IEEEfigurecaptionsepspace
\setbox\@tempboxa\hbox{\normalfont\normalsize
{#1.}\nobreakspace\nobreakspace #2}%
\ifdim \wd\@tempboxa >\hsize%
\setbox\@tempboxa\hbox{\normalfont\normalsize
{#1.}\nobreakspace\nobreakspace}%
\parbox[t]{\hsize}{\normalfont\normalsize
\noindent\unhbox\@tempboxa#2}%
\else%
\ifCLASSOPTIONconference
\hbox to\hsize{\normalfont\normalsize\hfil\box\@tempboxa\hfil}%
\else
\hbox to\hsize{\normalfont\normalsize\box\@tempboxa\hfil}%
\fi\fi\fi}
\makeatother

\def\BibTeX{{\rm B\kern-.05em{\sc i\kern-.025em b}\kern-.08em
    T\kern-.1667em\lower.7ex\hbox{E}\kern-.125emX}}

\begin{document}

\title{What Dating Apps Show About Us: A Sociotechnical
Measurement Study of Security and Privacy Weaknesses
in Android Dating Applications%
\thanks{This work was conducted using publicly available data.
Use of AI writing tools is disclosed: AI assistance was used in
drafting and editing portions of this paper. The authors are
fully responsible for the accuracy and integrity of all content.}
}

\author{
\IEEEauthorblockN{Ayush Daga}
\IEEEauthorblockA{George Mason University\\
adaga@gmu.edu}
\and
\IEEEauthorblockN{Laraib Asif}
\IEEEauthorblockA{George Mason University\\
lasif@gmu.edu}
\and
\IEEEauthorblockN{Siddharth Das Sarkar}
\IEEEauthorblockA{George Mason University\\
ssarkar7@gmu.edu}
\and
\IEEEauthorblockN{Sanchari Das}
\IEEEauthorblockA{George Mason University\\
sdas35@gmu.edu}
}
\maketitle

\begin{abstract}
Dating applications process highly sensitive personal data, including location, relationship intent, sexual orientation, and intimate communications, whose exposure can lead to documented real-world harms such as stalking, coercion, outing, and reputational damage~\cite{b27}. Despite these risks, prior work has not jointly examined the security and privacy properties of dating applications across multiple technical dimensions at scale. We present a measurement study of 127 Android dating applications, each with at least one million downloads, using an automated MobSF-based static analysis pipeline. We examine four dimensions of risk: permission declarations, manifest-level misconfigurations, cryptographic weaknesses, and third-party tracker integration. Across the corpus, we identified 964 permission declarations spanning three protection-level categories, of which 915 were classified as dangerous-level under our Android-based classification, with a mean of 7.20 and a median of 7 dangerous-level permissions per application. We also identified 708 exported-activity instances, 7 applications permitting cleartext traffic, and 12 applications using CBC encryption with PKCS padding.
Applications contained an average of 2.06 trackers, with a median of zero, and most contained no MobSF-detected third-party tracker SDK. Beyond measuring individual weaknesses, we examine whether these dimensions co-occur.
Applications with higher tracker counts declared \emph{fewer}, not more, dangerous-level permissions ($\rho = -0.281$, $p = 0.001$, $n = 127$), a result inconsistent with a simple shared-SDK-integration explanation in which tracker and permission counts would increase together. For context, we report findings from a general-app tracking study and a smaller prior dating-app study, while noting that differences in samples, years, and analysis pipelines preclude direct statistical comparison. Overall, our findings characterize recurring security and privacy weaknesses in applications that process uniquely sensitive personal data and highlight opportunities for improved developer practices, platform review, and future user-centered research.
\end{abstract}

\section{Introduction}
\label{sec:introduction}

Dating applications have become a primary medium for romantic
connection, with global downloads exceeding 200 million per
quarter~\cite{b1}. Unlike general social networking platforms,
dating applications require users to disclose a uniquely sensitive
category of personal information, including sexual orientation,
relationship intent, geographic location, and intimate photographs.
This data is shared under implicit expectations of contextual
privacy: users disclose information for the purpose of matchmaking,
and most reasonably expect that data to remain within that context~\cite{b2,b7,b29,wijenayake2025advancing,alizadeh2024matchmaker}.
However, the underlying
technical architectures of these applications frequently extend
data access well beyond the matchmaking purpose. In our
corpus of 127 widely deployed Android dating applications, 2
declared the \texttt{REQUEST\_INSTALL\_PACKAGES} permission,
91 declared \texttt{RECORD\_AUDIO} (both classified by Android
protection level in Section~\ref{sec:methodology}), and 33
embedded at least one third-party tracker SDK with data
collection practices that may be invisible to users; the majority
of applications in this corpus embedded no MobSF-detected
tracker SDK at all. Nissenbaum's framework of contextual
integrity~\cite{b29} captures why this matters: the privacy harm
arises not merely from the collection of data, but from its flow
to parties and purposes the user did not anticipate when making
the original disclosure.

Prior research has documented pieces of this problem. Studies have
recovered private messages from app caches~\cite{b12}, shown that
precise location can be extracted from API responses~\cite{b3},
catalogued dangerous permission requests in small samples of dating
apps~\cite{b4}, and measured tracker prevalence across mobile apps
more broadly~\cite{b17}. Each of these contributes important but
partial evidence. What the literature lacks is a study that jointly
measures all four dimensions on the same corpus and examines
whether they co-occur. 

We address that gap with the analysis of $127$
Android dating applications, each with at least one million
downloads, using an automated MobSF-based~\cite{b24} analysis
pipeline. We examine four dimensions of security and privacy risk: permission declarations, manifest-level
misconfigurations, code-level cryptographic weaknesses, and
third-party tracker integration, and we analyze their co-occurrence
using Spearman correlations across the full corpus. The research
questions are:

\begin{itemize}
\item \textbf{RQ1:} Which permissions do dating applications
  declare across Android protection levels, and how do these
  declarations distribute across the corpus?
\item \textbf{RQ2:} How prevalent are insecure cryptographic
  constructions and unsafe coding patterns in dating app codebases?
\item \textbf{RQ3:} What manifest-level misconfigurations are present,
  and how do they expand the attack surface available to
  co-resident apps or local adversaries?
\item \textbf{RQ4:} How deeply embedded is third-party tracking, and
  what does that mean for users who expect their data to stay
  within a matchmaking context?
\item \textbf{RQ5:} Do tracker integration and permission
  declarations co-occur across applications, and what
  interpretations are and are not supported by the observed
  association?
\end{itemize}

This paper makes four contributions. First, we present a joint, same-corpus measurement of permission, manifest, cryptographic, and tracker-integration weaknesses in Android dating applications at a
scale substantially larger than prior work in this space. Second, we report a statistically significant negative association between tracker count and dangerous-permission count, a result that runs counter to a shared-SDK-integration explanation. Third, we document
a corpus-construction methodology, including SHA-256-based deduplication and individual Google Play verification of package identity, download threshold, and application category, that
identifies and corrects a specific failure mode in which third-party APK repositories misattribute an installer application's own
permissions and metadata to the applications it was used to
download, which inflated multiple headline statistics in an earlier
version of this corpus by an order of magnitude. Fourth, we release
a replication artifact documenting this verification process
alongside the underlying data, intended to support scrutiny of both
the findings and the corpus itself.

Existing dating-app security research has generally taken one of two
forms: forensic or network-level studies examining a small number of
applications in depth~\cite{b3,b5,b12}, or permission-focused surveys
without corresponding code-level or tracker analysis~\cite{b4}. Studies
of general-purpose mobile tracking ecosystems have likewise not isolated
dating applications as a distinct category, despite their documented
sensitivity~\cite{b6,b17}. This fragmentation limits our understanding of
whether different security and privacy weaknesses co-occur within the
same applications. A study examining only one weakness dimension cannot
determine whether that weakness is associated with other security or
privacy properties in the same application. Our study addresses this gap
by jointly measuring permissions, manifest and code-level weaknesses, and
third-party tracker integration within a common corpus.

These findings carry specific implications that do not apply with
equal force to most other mobile application categories. The
information processed by dating applications is contextually
intimate in the sense that Nissenbaum~\cite{b29} identifies as
especially privacy-sensitive: location patterns may indicate daily
routines, usage timing may signal relationship-seeking behavior,
and for users of LGBTQIA+-focused platforms, installation alone may
constitute an inferred disclosure of sexual orientation~\cite{b27}.
Stalking, coercion, outing, and blackmail are documented outcomes
associated with dating-context data exposure~\cite{b13}. These risk-associated configurations are measurable properties of the ecosystem rather than isolated outliers, and this paper provides
the empirical basis for treating them as such in platform governance.

\section{Related Work}
Research on the security and privacy of dating applications has grown steadily over the past decade, reflecting the sensitivity of the data these platforms process and the scale of their user populations~\cite{b2,b10,b11}.

\subsection{Forensic and Network-Centric Studies}
Early forensic and network-level work established that dating
applications frequently store or transmit sensitive data
insecurely. These studies recovered plaintext messages and GPS coordinates from
local storage and API traffic across various platforms including FullCircle,
MiuMeet, Her, Hinge, Tinder, Badoo, and Skout~\cite{b12,b5,b13}. The largest corpus examined fifteen applications and found six vulnerable to exact location trilateration through API responses~\cite{b3}.

\subsection{Permission and Implementation Weaknesses}
Noah et al.~\cite[p.~671]{b4} examined thirteen dating applications and identified 78 dangerous permission requests spanning 15 types but did not include code-level or tracker analysis. Other prior works examined how older adults navigate dating-app privacy and
security risks~\cite{b33,b34,b35}, finding comprehension and
disclosure challenges not fully captured by permission analysis
alone. Prior work also finds gaps between permission semantics, privacy policies, and users' understanding of granted permissions~\cite{b8,b26,b36,b37}. On the cryptographic side, Egele et al.~\cite{b14} documented widespread cryptographic API misuse across
Android apps broadly; the CBC/padding-oracle weakness specifically
was formalized by Vaudenay~\cite[p.~534]{b32} in 2002 and demonstrated
practically by Rizzo and Duong~\cite[p.~1]{b9} in 2010, and still appears
in our 2026 dataset.
\subsection{Third-Party Tracking and Contextual Privacy}
Razaghpanah et al.~\cite{b17} and Binns et al.~\cite{b6} measured tracking library prevalence across a large sample of mobile apps and found them nearly universal
in popular applications. Grace et al.~\cite{b18} showed that
advertising SDKs routinely accessed device resources beyond what
their stated purpose required. The theoretical framing for why this
matters in dating contexts comes from Nissenbaum~\cite{b29}, whose
notion of contextual integrity captures the key issue: it is not
just that trackers collect data, but that they move that data into
an advertising context that violates the social norms of the
matchmaking context in which it was originally disclosed.

\subsection{Platform Safety and Governance}
Beyond technical findings, O'Brien et al.~\cite{b31} analyzed
documentation from five popular UK dating platforms and found
safeguarding approaches that are inconsistent, platform-defined, and
largely reactive, revealing a gap between user risk exposure and the
governance mechanisms deployed to address it, one that spans both
platform policy and technical architecture.

\section{Dataset and Methodology}
\label{sec:methodology}
We adopt our study design from prior works~\cite{stevenson2025your,kishnani2025security,surani2023security,neupane2022data,das2024design,akanji2026cost} comprising six stages: application discovery, inclusion screening, APK acquisition, automated static analysis, result extraction, and aggregation. All
APK files were obtained from publicly available sources and analyzed
statically without being executed on live devices. No human-subject data were collected, and no application was
executed using a real user account; Section~\ref{sec:ethics}
discusses the scope and limits of this framing.

\begin{figure*}[t]
\centering
\resizebox{\textwidth}{!}{%
\begin{tikzpicture}[>=latex, font=\small]
  \tikzstyle{boxbase}=[rectangle, rounded corners=8pt, draw=black!70,
              very thick, minimum width=2.9cm, minimum height=4.0cm,
              align=center, inner sep=6pt]
  \tikzstyle{hd}=[font=\bfseries\normalsize, align=center]
  \tikzstyle{bd}=[font=\small, align=center, text=black!80]

  \node[boxbase, fill=blue!10]   (s1) at (0,0)   {};
  \node[boxbase, fill=green!10,  right=0.7cm of s1] (s2) {};
  \node[boxbase, fill=orange!12, right=0.7cm of s2] (s3) {};
  \node[boxbase, fill=red!10,    right=0.7cm of s3] (s4) {};
  \node[boxbase, fill=purple!10, right=0.7cm of s4] (s5) {};
  \node[boxbase, fill=teal!10,   right=0.7cm of s5] (s6) {};

  \node[hd,text width=2.5cm] at ($(s1)+(0,0.50)$) {Selection\\Criteria};
  \node[hd,text width=2.5cm] at ($(s2)+(0,0.50)$) {Application\\Discovery};
  \node[hd,text width=2.5cm] at ($(s3)+(0,0.50)$) {APK\\Acquisition};
  \node[hd,text width=2.5cm] at ($(s4)+(0,0.50)$) {Automated\\Static Analysis};
  \node[hd,text width=2.5cm] at ($(s5)+(0,0.50)$) {Result\\Extraction};
  \node[hd,text width=2.5cm] at ($(s6)+(0,0.50)$) {Aggregation \&\\Evaluation};

  \node[bd,text width=2.5cm] at ($(s1)+(0,-1.05)$)
    {Define inclusion\\thresholds and\\analysis scope};
  \node[bd,text width=2.5cm] at ($(s2)+(0,-1.05)$)
    {Search, screen,\\and validate apps\\from Google Play};
  \node[bd,text width=2.5cm] at ($(s3)+(0,-1.05)$)
    {Collect APKs from\\public Android\\repositories};
  \node[bd,text width=2.5cm] at ($(s4)+(0,-1.05)$)
    {Run MobSF scans\\and retrieve JSON\\security reports};
  \node[bd,text width=2.5cm] at ($(s5)+(0,-1.05)$)
    {Parse permissions,\\manifest, code,\\and tracker data};
  \node[bd,text width=2.5cm] at ($(s6)+(0,-1.05)$)
    {Normalize metrics,\\compare apps,\\and report findings};

  \draw[-latex, very thick, draw=black!60] (s1.east)--(s2.west);
  \draw[-latex, very thick, draw=black!60] (s2.east)--(s3.west);
  \draw[-latex, very thick, draw=black!60] (s3.east)--(s4.west);
  \draw[-latex, very thick, draw=black!60] (s4.east)--(s5.west);
  \draw[-latex, very thick, draw=black!60] (s5.east)--(s6.west);
\end{tikzpicture}}
\caption{\normalsize Overview of the six-stage dataset construction and static analysis methodology.}
\label{fig:method}
\end{figure*}
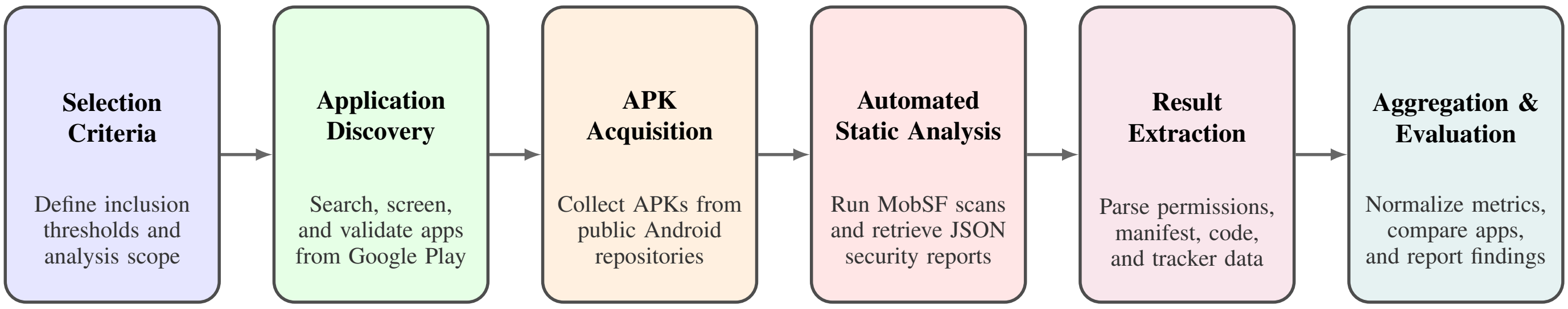

\subsection{Application Discovery and Inclusion Criteria}

We systematically identified dating applications on the Google Play
Store using six search terms: ``dating,'' ``online dating,''
``dating apps,'' ``matchmaking,'' ``meet singles,'' and
``relationship apps.'' These terms were selected to cover the range
of vocabulary used in app-store listings for this category without
introducing bias toward a particular sub-type of dating service.
The initial search returned exactly 300 candidate applications
across all six queries after automated deduplication by package
name.

\textbf{Exact exclusion flow.} Table~\ref{tab:flow} reports the
exact number of applications removed at each screening stage,
summing precisely to the final corpus of 127 with no
approximation.

\begin{table}[t]
\caption{Exact Application-Selection Flow}
\label{tab:flow}
\centering
\footnotesize
\begin{tabular}{|p{4.6cm}|c|c|}
\hline
\textbf{Stage} & \textbf{Removed} & \textbf{Remaining} \\
\hline
Initial six-query search (deduplicated) & --- & 300 \\
\hline
Duplicate / regional / white-label variants & 47 & 253 \\
\hline
Below 1M-download threshold & 38 & 215 \\
\hline
Failed dating-app validation criteria & 48 & 167 \\
\hline
No APK obtainable from any repository & 31 & 136 \\
\hline
Failed integrity/repackaging check & 9 & 127 \\
\hline
\textbf{Final corpus} & & \textbf{127} \\
\hline
\end{tabular}
\end{table}

\textbf{Download threshold.} To focus on applications with meaningful
real-world reach, we retained only those displaying at least
one million downloads in the Google Play Store listing at the time
of collection. Google Play reports downloads in ranges rather than
exact counts (e.g., ``1M+,'' ``10M+,'' ``100M+''); we treated any
app meeting or exceeding the 1M+ threshold as eligible. We recorded
the displayed download range for each app in our dataset.

\textbf{Validation as dating applications.} To confirm that included
applications were genuinely dating or social-matchmaking services,
each candidate was manually reviewed against three criteria:
(1)~the app's primary stated purpose on its Play Store listing was
romantic or social matchmaking; (2)~the app required users to create
a profile describing personal attributes and preferences; and
(3)~the app's core functionality involved connecting users for
romantic or social purposes. Applications that did not satisfy all
three criteria, including general social networking apps,
friendship-only platforms, and apps for which matchmaking was a
peripheral rather than primary feature, were excluded; 48 were
removed at this stage, as reported in Table~\ref{tab:flow}.

\textbf{Handling duplicates and regional variants.} Each candidate's
Android package name was verified against its Google Play listing to
confirm it was an independently published application rather than a
rebranded or region-specific variant of another app already in the
corpus. Where the same underlying product appeared under multiple
package names (e.g., localized builds or white-label variants), only
the most widely distributed version was retained. Applications with
identical package names found in multiple repositories were collected
only once.

\textbf{Package name verification.} For every application in the final
corpus, we confirmed that the package name obtained from third-party
repositories matched the official Google Play listing, providing a
basic check that the collected APK corresponds to the advertised
application. Discrepancies in package name or publisher identity
were treated as grounds for exclusion. We note that package-name
matching confirms the identity of the declared package, not
byte-for-byte equivalence with the officially distributed binary;
Section~\ref{sec:limitations} discusses the signing-certificate
verification that would be needed to close this gap fully.

A replication artifact (\url{https://osf.io/q8g65/}, access-restricted during review) provides the full corpus package list, per-application
MobSF scores and findings on permissions, manifest configurations, and code-level issues, a consolidated scorecard, and the analysis notebooks and replication scripts used to compute all of this paper's statistics and figures.

\subsection{APK Acquisition and Version Recording}

APK files were collected from four publicly accessible Android
distribution repositories: APKPure~\cite{b20}, Evozi APK
Downloader~\cite{b21}, APKMonk~\cite{b22}, and
Uptodown~\cite{b23}. Direct APK download from Google Play is not
supported by the platform's API, making third-party repositories the
standard approach for large-scale Android measurement
studies.

For each collected APK, we recorded the following metadata: Android
package name, version code, version name, file size, and acquisition
date. Acquisition was performed between October~2025 and
February~2026. When an application was available from multiple
repositories, we selected the version with the highest version code
to approximate the most recent available release. Applications for
which no APK could be obtained from any repository were excluded
from the corpus; 31 applications were excluded on this basis, as
reported in Table~\ref{tab:flow}.

\textbf{Integrity verification.} For each collected APK, we computed
a SHA-256 hash and compared it against any publicly available
reference hashes where such records existed. APKs flagged by MobSF's
automated repackaging-detection heuristics as potentially modified
were excluded from analysis. In total, nine APKs were excluded after
integrity checks. We note that SHA-256 verification against Play
Store-hosted binaries was not possible for all apps because Google
Play does not publicly expose APK hashes, so verification was
partial rather than comprehensive.

\textbf{Version-integrity limitations.} Third-party repository APKs
may differ from the current Play Store version in
ways not detectable by repackaging heuristics alone
(Section~\ref{sec:limitations}).

\subsection{Automated Static Analysis}

We analyzed all 127 applications using Mobile Security Framework
(MobSF) version 4.4.5~\cite{b24}, an open-source framework that
statically inspects APKs by decompiling bytecode, parsing
\texttt{AndroidManifest.xml}, and matching embedded library
signatures. The scanning workflow was fully automated via the MobSF
REST API: a Python script submitted each APK, triggered analysis,
and retrieved the resulting JSON report, ensuring all applications
were processed through an identical pipeline with no manual
variability.

Our analysis covered four dimensions: (i)~\textbf{Permission Declarations}: manifest-declared permissions corresponding to elevated or sensitive platform capabilities, interpreted as declaration-level observations rather than confirmed runtime access;
(ii)~\textbf{Manifest-Level Exposure}: exported components, backup settings, and network security configuration; (iii)~\textbf{Code-Level Weaknesses}: cryptographic misuse patterns, insecure SSL configurations, unsafe data storage, and debugging artifacts in production builds; and (iv)~\textbf{Tracker Integration}: third-party tracker identifiers matched via the Exodus Privacy signature database embedded in MobSF. We additionally report MobSF's 0--100 \textbf{Composite Security Score} as a summary metric rather than as a separate analysis dimension.

\textbf{Permission protection-level classification.} We use
``dangerous permission'' throughout this paper to refer
specifically to Android's \emph{dangerous} protection level, which
requires an explicit runtime consent dialog, and not to
special-access, signature, or normal-level declarations.
Table~\ref{tab:findings} classifies each declaration accordingly.
\emph{Dangerous} permissions require runtime consent (e.g.,
\texttt{CAMERA}, \texttt{RECORD\_AUDIO}, \texttt{POST\_NOTIFICATIONS}
since API~33). \emph{Special-access} (appop) permissions are granted
via a separate Settings screen, several of which are restricted by Play policy
(e.g., \texttt{REQUEST\_INSTALL\_PACKAGES}). \emph{Signature}
permissions are not grantable to third-party apps
(\texttt{READ\_LOGS}). \emph{Normal} permissions are granted
automatically (\texttt{GET\_TASKS}). Deprecation is a separate axis
from protection level (e.g., \texttt{USE\_CREDENTIALS} is
normal-level but deprecated since API~23); this distinction is noted where
relevant. We additionally extracted per-application
\texttt{targetSdkVersion} for all 127 applications (median API~35;
range 14--37): 118 (92.9\%) target API~28 or higher, and 111
(87.4\%) target API~31 or higher. These values condition
interpretations in Sections~\ref{sec:manifest}
and~\ref{sec:discussion}. Nine applications targeting APIs below 28 most
plausibly reflect older releases from third-party repositories
(Section~\ref{sec:limitations}).

\textbf{MobSF composite score interpretation.} MobSF's score
penalizes each detected finding according to an internal severity
weighting. Tracker count is not factored into the score and was
treated as an independent variable. The risk groupings we report
(30--34, 35--44, 45--49, 50--61) are author-defined groupings of
the continuous score, created to aid presentation; they are not
official MobSF severity categories, and MobSF does not define
thresholds. We use them only to describe the shape of the score
distribution (Fig.~\ref{fig:scores}) and not to construct downstream
statistical comparisons, since the manifest- and code-level findings
that determine the groupings are the same findings reported
elsewhere in this paper.

We note the following analysis limitations, discussed further in
Section~\ref{sec:limitations}. MobSF-based static analysis does not observe runtime behavior,
dynamically loaded code paths, or server-side controls.
Every finding in this study represents a declared or statically
detectable configuration, not a confirmed exploit. Some flagged
patterns, particularly CBC padding mode and world-writable storage
settings, may originate in third-party library code rather than
first-party application logic. We report findings both at the
application level and, where relevant, as component-instance counts.
Claims of exploitability are not made; we use ``finding,''
``pattern,'' or ``potential weakness'' rather than ``vulnerability''
for individual MobSF flags.

Several permissions, most
prominently \texttt{SYSTEM\_ALERT\_WINDOW} (25 of 127
applications), along with \texttt{REQUEST\_INSTALL\_PACKAGES} (2)
and \texttt{ACCESS\_BACKGROUND\_LOCATION} (3), are ones for which
we found no evident first-party justification based on the
permission's typical use and our manual-validation subsample
(Section~\ref{sec:validation}), following the rationale of Noah et
al.~\cite{b4}. Because we did not code application features against
permissions across the full corpus, this is a descriptive
observation rather than a validated classification, and some
declarations may reflect SDK requirements rather than deliberate
first-party design.

\subsection{Manual Validation}
\label{sec:validation}
We inspected 15 applications, sampled by a seeded random
draw (seed 20260803) stratified across three score bands: five
applications each from the 30--44, 45--49, and 50--61 bands.
Against the MobSF output: cleartext was flagged in 2 applications;
CBC/PKCS5 padding appeared in 6, mostly in third-party SDKs; and
\texttt{RECORD\_AUDIO} was declared by 8, of which 5 had a matching
voice/video feature on their public store listing, 2 had none, and 1
was ambiguous. \texttt{REQUEST\_INSTALL\_PACKAGES} was declared by
none of the 15 sampled applications, so the manual validation could
not assess its origin; given the permission's low corpus-wide
prevalence (2 of 127 applications, 1.6\%), this gap in the sample
is unlikely to materially affect the corpus-level finding. Permission, cleartext, and CBC findings were read directly from MobSF
output. Store-listing feature matching was independently coded by two
authors (A.D. and L.A.) for all 8 sampled applications declaring
\texttt{RECORD\_AUDIO}, with complete agreement on all 8 codes. The
exported-activity purpose classification was coded by one author and
verified by the second, with disagreements resolved by discussion; no
inter-coder agreement statistic is reported for that classification.
Store-listing checks reflect listings as of August~2026.

\subsection{Data Extraction and Quantitative Analysis}

JSON reports were parsed using Python scripts. We report both
\emph{application-level prevalence} (number of applications exhibiting
an issue) and \emph{aggregate finding counts} (total instances across
the corpus). Tracker counts and composite scores were treated as
continuous variables for correlation analysis. Co-occurrence between
weakness classes was analyzed using Spearman's rank correlation on
per-application finding counts, chosen for its robustness to
non-normal distributions. All correlation statistics reported in this paper were computed directly from the per-application MobSF JSON reports using
replication scripts included in the artifact.

\section{Results}
\label{sec:results}

\subsection{Permission Exposure (RQ1)}

MobSF reported 964 declarations among the 33 elevated or sensitive permission types analyzed (dangerous, special-access, and signature levels) across the 127 applications, of which 915 are dangerous-level (Table~\ref{tab:findings}). The descriptive
statistics reported below (mean, median) refer specifically
to the 915 dangerous-level declarations, not the full 964.
The most frequently declared were \texttt{POST\_NOTIFICATIONS}
(111 apps, 87.4\%), \texttt{CAMERA} (101, 79.5\%), and
\texttt{ACCESS\_COARSE\_LOCATION} (99, 78.0\%). Location permissions
were broadly declared: \texttt{ACCESS\_FINE\_LOCATION} appeared in 98
applications (77.2\%) in addition to \texttt{ACCESS\_COARSE\_LOCATION}.
\texttt{WRITE\_EXTERNAL\_STORAGE} (96, 75.6\%) and
\texttt{RECORD\_AUDIO} (91, 71.7\%) were also common.
Account- and identity-related permissions were declared by only a
small minority of applications. \texttt{GET\_ACCOUNTS} (23,
18.1\%) is dangerous-level; \texttt{USE\_CREDENTIALS} (7, 5.5\%),
\texttt{MANAGE\_ACCOUNTS} (5, 3.9\%), and
\texttt{AUTHENTICATE\_ACCOUNTS} (1, 0.8\%) are deprecated
account-management APIs classified as normal-level under Android's
current documentation, despite MobSF's internal tooling labeling
them dangerous; we report them separately from the 915-declaration
dangerous total for this reason.

We describe several permissions below as having no \emph{evident}
first-party justification, based on the permission's typical use
and our manual-validation subsample; we did not code application
features against permissions across the full corpus, so this is a
descriptive observation rather than a validated proportionality
claim (Section~\ref{sec:limitations}).
\texttt{SYSTEM\_ALERT\_WINDOW} appeared in 25 applications (19.7\%),
granting overlay capability that, if exercised, is associated with
interface-spoofing risks; whether this capability is actively used
was not determinable from static analysis alone.
\texttt{REQUEST\_INSTALL\_PACKAGES} was declared by only 2
applications (1.6\%); prior work attributes such declarations to
embedded advertising or analytics SDKs~\cite{b4,b15}, but given its
low prevalence in this corpus we do not treat it as a notable
finding here. Additional high-sensitivity declarations included
\texttt{READ\_PHONE\_STATE} (38, 29.9\%),
\texttt{ACCESS\_BACKGROUND\_LOCATION} (3, 2.4\%),
\texttt{READ\_LOGS} (2, 1.6\%), and \texttt{CALL\_PHONE} (2, 1.6\%).
The median number of declared dangerous permissions per application
was 7 (mean 7.20); the highest-declaring application requested 17,
while the lowest declared none, demonstrating that equivalent dating applications in the corpus exhibit markedly different privilege footprints.

\textbf{Permission categorization.} Across the 33 declared 
types, we distinguish three interpretive groups~\cite{b4}, in
addition to the protection-level classification described in
Section~\ref{sec:methodology}. \textit{Functionality-aligned}
permissions (\texttt{CAMERA}, \texttt{ACCESS\_FINE\_LOCATION},
\texttt{POST\_NOTIFICATIONS}) have clear matchmaking
justifications and account for the corpus's most frequent
declarations. \textit{Conditionally justifiable} permissions such
as \texttt{RECORD\_AUDIO} (91 apps) may support optional features;
however, of the 8 sampled applications declaring
\texttt{RECORD\_AUDIO} in our manual-validation subsample, 2 showed
no visible voice or video feature on their public store listing and
1 was ambiguous, consistent with SDK-origin declarations in those
instances (Section~\ref{sec:validation}). \textit{Declarations
without evident first-party justification}, most notably
\texttt{SYSTEM\_ALERT\_WINDOW} (25 apps), have no obvious
matchmaking function based on the permission name and our
manual-validation subsample (a descriptive observation rather than
a validated classification; Section~\ref{sec:limitations}).

Conditioning on target SDK clarifies how these declarations relate
to platform behavior. Of the 96 applications declaring
\texttt{WRITE\_EXTERNAL\_STORAGE}, 85 (88.5\%) target API~30 or
higher, where the permission has no effect under Android’s scoped-storage model. The three deprecated account-management permissions
(\texttt{USE\_CREDENTIALS}, \texttt{AUTHENTICATE\_ACCOUNTS},
\texttt{MANAGE\_ACCOUNTS}), classified as normal-level and excluded from the dangerous-permission total above, are declared by too few applications (7, 1, and 5 respectively) to support a corpus-level
claim about their platform-version behavior.

\subsection{Cryptographic and Code-Level Weaknesses (RQ2)}

\begin{figure*}[t]
\centerline{\includegraphics[width=0.75\textwidth]{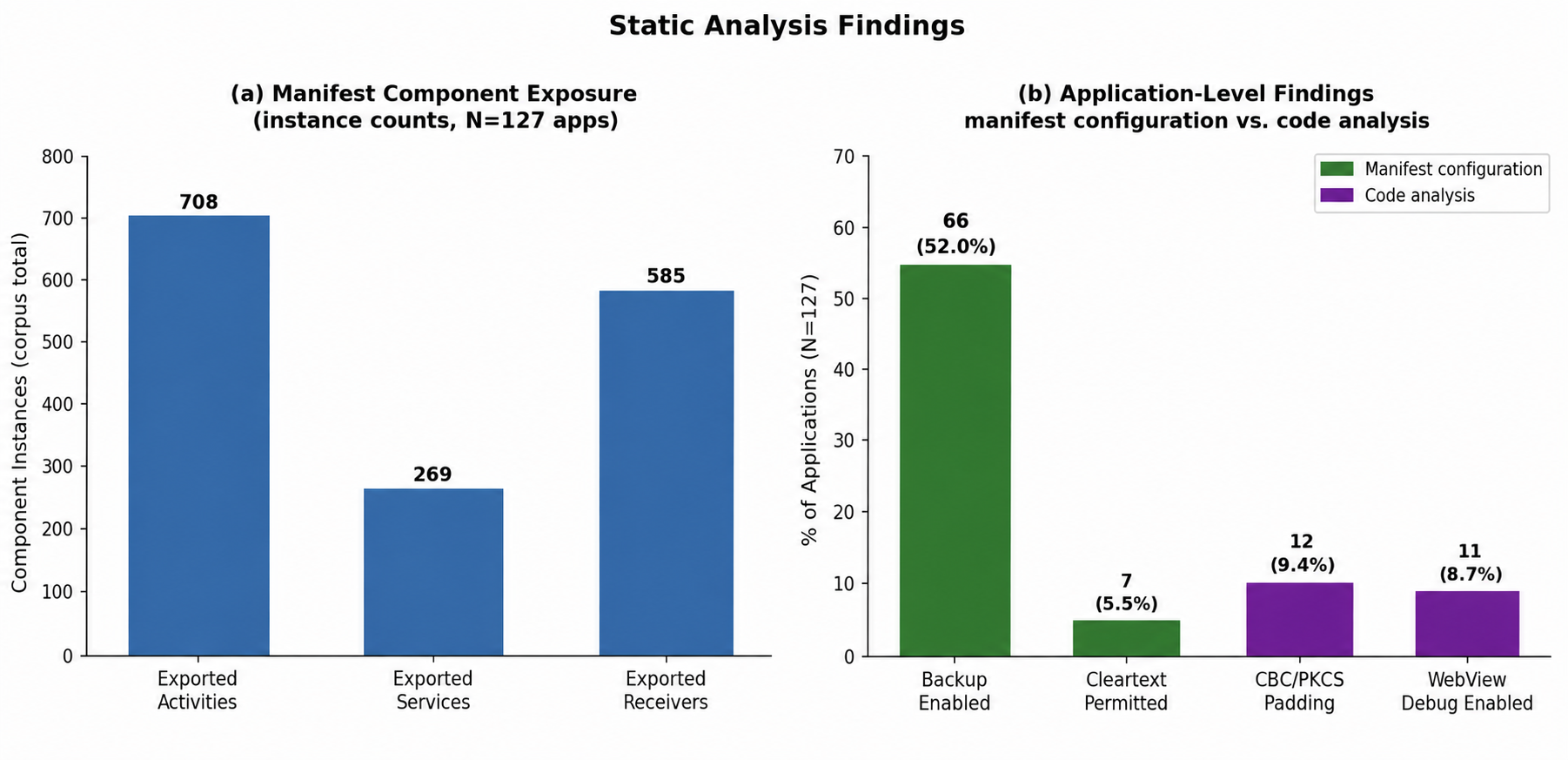}}
\caption{Static analysis findings. (a)~Manifest component exposure,
reported as component-instance counts, since a single application may
declare multiple exported components; (b)~application-level findings,
reported as the number of affected applications with percentages of
the $N=127$ corpus, covering manifest configuration (green) and code
analysis (purple).}
\label{fig:analysis}
\end{figure*}

Fig.~\ref{fig:analysis} summarizes high-risk findings across the
manifest and code layers. The most prevalent code-level finding was
CBC encryption with PKCS5/PKCS7 padding in 12 applications (9.4\%).
This construction does not provide authenticated encryption and is
associated with padding-oracle weaknesses first formalized by
Vaudenay~\cite{b32} and later demonstrated in practical attack
settings by Rizzo and Duong~\cite{b9}. Based on manual inspection of a subset (Section~\ref{sec:validation}),
this pattern commonly appeared in third-party library namespaces,
suggesting SDK inheritance rather than first-party cryptographic design. The
presence of the pattern does not confirm that encrypted data is sensitive or that the construction is exploitable in normal app use; a padding-oracle attack specifically requires a reachable
oracle that leaks padding-validity information and attacker access to the relevant ciphertext, neither of which static analysis can confirm.

Remote WebView debugging was enabled in 11 applications
(8.7\%). This setting, controlled by
\texttt{WebView.setWebContentsDebuggingEnabled(true)}, allows any
USB-connected debugger to inspect WebView contents at runtime. Its
presence in production builds is generally considered a deployment
oversight rather than intentional design. Nine applications used world-writable \texttt{SharedPreferences}
files, and four used world-readable ones. These settings
potentially allow other apps on the same device to read or modify
stored application data. Whether this exposure affects sensitive
data (authentication tokens, user settings, cached messages)
depends on what each specific app stores in those preference files;
static analysis cannot determine this without runtime context. Debug configuration remained active in 4 production builds. This
typically manifests as \texttt{android:debuggable=true} in the
manifest, which enables runtime debugging and code injection via ADB.

We also identified insecure WebView implementations in 8
applications (accepting all SSL certificates or enabling file
access from user-controlled URLs), insecure SSL handling in 2
(disabling certificate validation or trusting self-signed
certificates), and weak encryption algorithms in 6 (deprecated weak
ciphers or ECB-mode AES). Separately, 21 applications (16.5\%)
implement SSL certificate pinning, a defensive measure rather than
a weakness. Each weakness finding is associated with potential
weakening of transport or storage security, though confirming
exploitability would require runtime analysis beyond the scope of
this study.

\subsection{Manifest-Level Exposure and Misconfiguration (RQ3)}
\label{sec:manifest}

Across the corpus we identified $708$ exported-activity, $269$ exported-services and $585$ exported-receivers \emph{instances} at the component level. At the application level, $112$ of
$127$ apps (88.2\%) declared at least one exported activity, with a
median of $3$ per app, a minimum of $0$, and a maximum of $62$.

Not all exported components represent equivalent risk. Among the
exported activities we could classify through manifest inspection,
common categories included launcher activities and home-screen
shortcuts, deep-link handlers for external URL routing, notification
response and action handlers, and activities without recognizable
intent filters whose purpose was unclear from the manifest alone.

At the application-configuration level, 66 applications (52.0\%)
had \texttt{android:allowBackup=true} in their manifests. For apps
that handle message history, intimate photographs, and
authentication tokens, this setting may enable local data extraction
under device-access scenarios without requiring any
application-level weakness; however, For 52 of these 66 applications (target API~31 or higher), Android~12
and later restricts \texttt{adb backup} for non-debuggable applications;
however, cloud backup and device-to-device transfer follow separate
backup mechanisms and configuration rules. For the
remaining 14 applications targeting lower API levels, this
default-exclusion scoping does not apply.

Regarding cleartext traffic: 7 applications (5.5\%) permitted it.
Manual inspection of a subset (Section~\ref{sec:validation}) found
that most used a globally permissive configuration rather than a
domain-scoped allowlist. All 7 cleartext-permitting applications
target API~28 or higher, where Android sets \texttt{usesCleartextTraffic} to false by default; the configuration therefore
reflects an explicit configuration rather than the platform default.

\subsection{Tracker Integration and Security Scores (RQ4)}
\label{sec:trackers}

94 applications (74.0\%) contained zero MobSF-detected third-party
trackers. The corpus average was 2.06 trackers (median: 0), with 8
applications (6.3\%) embedding 10 or more. The four most
tracker-heavy applications embedded 27, 26, 25, and 22 trackers
respectively.

\textbf{Tracker categories.} MobSF identified $60$
unique third-party tracker SDKs. Examined by individual deployment
frequency, Google Firebase Analytics was the most prevalent tracker,
appearing in 25 of 127 applications (19.7\%), followed by Google
AdMob (20, 15.7\%) and Facebook Login (18, 14.2\%). Facebook
Analytics, Facebook Share, and Google Crashlytics each appeared in
16 applications (12.6\%). AppsFlyer appeared in 10 (7.9\%), and
Google Analytics, IAB Open Measurement, and Adjust each appeared in
7 (5.5\%).

\textbf{Tracker ownership.} Ownership remains concentrated among a
small number of large technology companies, led by Google- and
Meta-affiliated SDKs. Bundling an SDK indicates technical capability
for its operator to collect data through the app; it does not
establish that data was transmitted, retained, or collected without
consent.

\begin{figure*}[t]
\centerline{\includegraphics[width=0.50\textwidth]{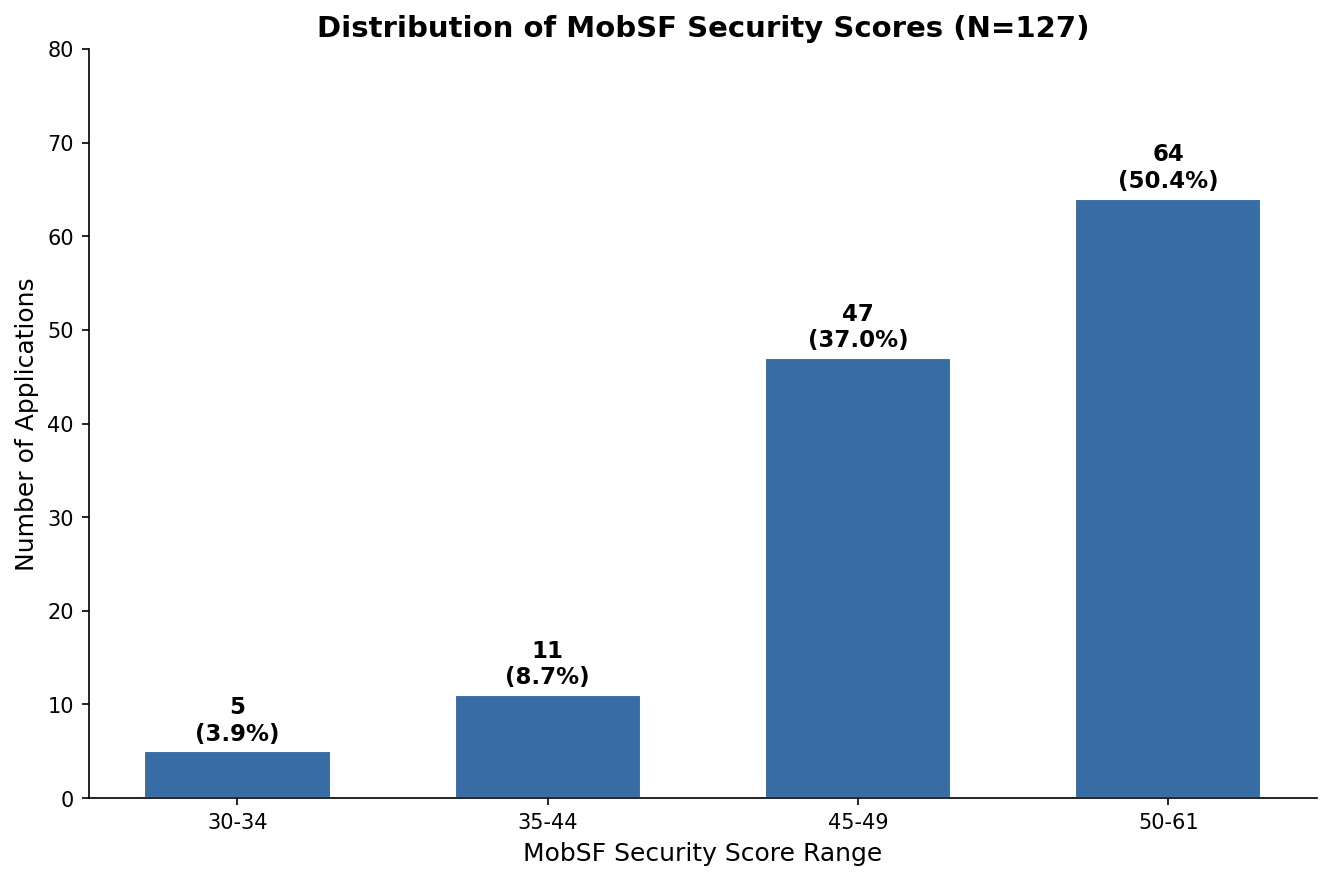}}
\caption{Security score distribution across 127 dating applications.
Shaded ranges (30--34, 35--44, 45--49, 50--61) are author-defined
groupings of the continuous MobSF score for presentation only and do
not correspond to MobSF-defined severity thresholds.}
\label{fig:scores}
\end{figure*}

MobSF composite scores ranged from 30 to 61 (mean: 48.39, median:
50). Score bands (author-defined for presentation, not an official
MobSF classification): 30--34: 5 apps (3.9\%); 35--44: 11 (8.7\%);
45--49: 47 (37.0\%); 50--61: 64 (50.4\%). The distribution is shown
in Fig.~\ref{fig:scores}.

\begin{table}[t]
\caption{Tracker Category Summary (60 Unique SDKs, $N=127$ Apps, per MobSF/Exodus Privacy tags)}
\label{tab:tracker_cats}
\centering
\footnotesize
\begin{tabular}{|p{3.6cm}|c|}
\hline
\textbf{MobSF Category Tag} & \textbf{Unique SDKs} \\
\hline
Analytics (only) & 17 \\
Advertisement (only) & 11 \\
Advertisement + Analytics & 4 \\
Profiling + Analytics & 2 \\
Location + Profiling + Analytics & 2 \\
Advertisement + Identification + Profiling + Analytics & 2 \\
Crash Reporting & 2 \\
Identification (only) & 1 \\
Advertisement + Identification & 1 \\
Location + Advertisement + Analytics & 1 \\
No category tag reported & 17 \\
\hline
\textbf{Total (unique)} & \textbf{60} \\
\hline
\end{tabular}
\end{table}

\subsection{Co-occurrence and Correlation Analysis (RQ5)}
\label{sec:cooccurrence}

Treating each weakness class in isolation can obscure whether
weaknesses tend to appear together within the same applications. We
examined the correlation between tracker count and dangerous
permission count using Spearman's rank correlation. We report this
as a descriptive association only; it should not be read as
establishing a causal relationship or as demonstrating that
co-occurring weaknesses compound to produce additional harm.

\textbf{Tracker count and dangerous-permission count are negatively
associated.} Applications embedding more third-party trackers
declared \emph{fewer} dangerous-level permissions
(Spearman $\rho = -0.281$, $p = 0.001$, $N = 127$). This runs
counter to a simple shared-SDK-integration account, under which more
third-party SDKs would be expected to increase both counts. We do
not have a confirmed explanation for the negative direction. One
possibility is that applications with heavier third-party
monetization are larger or more established products with more
disciplined permission requests, while applications with fewer
trackers show greater variance in permission declarations. 

\textbf{Comparison with prior measurements.} For context, a
large-sample study of general mobile applications reports a median
of 3.1 trackers~\cite{b17}, and a smaller prior study of 13 dating
applications reports a median of 5.2 dangerous permissions~\cite{b4}.
Our corpus shows a mean of 2.06 trackers (median 0) and a mean of
7.20 dangerous-level permission declarations (median 7) per
application. We stress that these figures are not directly
comparable: they were produced in different years, on different
samples, using different analysis pipelines, and mix mean and
median measures across studies. We report the prior numbers only as
contextual benchmarks and do not claim a statistically validated
difference; a matched control corpus of general social applications
analyzed through the identical MobSF pipeline would be required to
establish such a comparison, which we leave to future work.

\begin{table}[t]
\caption{Permission Declarations by Android Protection Level ($N=127$ apps, 964 declarations, 33 types)}
\label{tab:findings}
\begin{center}
\footnotesize
\begin{tabular}{|p{5.2cm}|c|}
\hline
\textbf{Dangerous (Runtime-Granted)} & \textbf{Freq.} \\
\hline
\texttt{POST\_NOTIFICATIONS}         & 111 \\
\texttt{CAMERA}                      & 101 \\
\texttt{ACCESS\_COARSE\_LOCATION}    & 99  \\
\texttt{ACCESS\_FINE\_LOCATION}      & 98  \\
\texttt{WRITE\_EXTERNAL\_STORAGE}    & 96  \\
\texttt{RECORD\_AUDIO}               & 91  \\
\texttt{READ\_EXTERNAL\_STORAGE}     & 86  \\
\texttt{READ\_MEDIA\_IMAGES}         & 51  \\
\texttt{READ\_PHONE\_STATE}          & 38  \\
\texttt{READ\_MEDIA\_VIDEO}          & 33  \\
\texttt{GET\_ACCOUNTS}               & 23  \\
\texttt{READ\_MEDIA\_AUDIO}          & 20  \\
\texttt{READ\_MEDIA\_VISUAL\_USER\_SELECTED} & 18 \\
\texttt{BLUETOOTH\_CONNECT}          & 13  \\
\texttt{READ\_CONTACTS}              & 10  \\
\texttt{READ\_PHONE\_NUMBERS}        & 4   \\
\texttt{READ\_CALENDAR}              & 4   \\
\texttt{WRITE\_CALENDAR}             & 4   \\
\texttt{ACCESS\_MEDIA\_LOCATION}     & 4   \\
\texttt{ACCESS\_BACKGROUND\_LOCATION} & 3  \\
\texttt{WRITE\_CONTACTS}             & 3   \\
\texttt{CALL\_PHONE}                 & 2   \\
\texttt{NEARBY\_WIFI\_DEVICES}       & 2   \\
\texttt{SEND\_SMS}                   & 1   \\
\hline
\textbf{Subtotal (24 types)} & \textbf{915} \\
\hline
\textbf{Special Access (App-Ops)} & \textbf{Freq.} \\
\hline
\texttt{SYSTEM\_ALERT\_WINDOW}       & 25 \\
\texttt{SCHEDULE\_EXACT\_ALARM}      & 8  \\
\texttt{WRITE\_SETTINGS}             & 5  \\
\texttt{REQUEST\_INSTALL\_PACKAGES}  & 2  \\
\texttt{ACCESS\_NOTIFICATION\_POLICY} & 2 \\
\texttt{REQUEST\_IGNORE\_BATTERY\_OPTIMIZATIONS} & 2 \\
\hline
\textbf{Subtotal (6 types)} & \textbf{44} \\
\hline
\textbf{Signature} & \textbf{Freq.} \\
\hline
\texttt{MOUNT\_UNMOUNT\_FILESYSTEMS} & 2 \\
\texttt{READ\_LOGS}                  & 2 \\
\texttt{INTERACT\_ACROSS\_USERS}     & 1 \\
\hline
\textbf{Subtotal (3 types)} & \textbf{5} \\
\hline
\textbf{Total (33 types)} & \textbf{964} \\
\hline
\end{tabular}
\end{center}
\end{table}
\section{Discussion and Implications}
\label{sec:discussion}

Every result in this study reflects a statically detectable
configuration, not a confirmed instance of runtime data access,
transmission, or exploitation. Our findings therefore indicate what
an application is configured to potentially expose, rather than
what it demonstrably does expose at runtime, since static analysis
cannot determine whether a given code path is actually reached
during execution. This does not diminish their significance, since
a corpus-wide pattern of permissive configuration is itself a
meaningful indicator of development practice, but it bounds what
can be concluded from static measurement alone.

\subsection{Permission Overreach and SDK-Driven Privilege Inflation}

The permission footprint documented in Section~\ref{sec:results}
includes declarations that extend beyond core dating-app
functionality, though at a smaller scale than a naive reading of
raw permission counts would suggest. \texttt{SYSTEM\_ALERT\_WINDOW},
declared by 25 applications (19.7\%), has no evident matchmaking use
case; its overlay capability, if exercised, is associated with
interface-spoofing risk. \texttt{RECORD\_AUDIO} grants microphone
access that our manual validation found unmatched by any visible
voice or video feature in 2 of the 8 sampled applications declaring
it, with 1 further case ambiguous. We note that
\texttt{REQUEST\_INSTALL\_PACKAGES}, sometimes treated in prior work
as a marker of SDK-driven overreach, was declared by only 2
applications (1.6\%) in this corpus and does not support a corpus-level claim here. The dangerous-level \texttt{GET\_ACCOUNTS} permission (23 applications, 18.1\%) can provide access to account information on supported platform configurations, although static analysis cannot establish whether the permission is exercised at runtime; as noted in Section~\ref{sec:limitations}, we assessed
these justifications on a manual-validation subsample rather than
corpus-wide.

An SDK-driven explanation remains plausible for individual
permissions even where corpus-wide prevalence is low: prior
analyses attribute \texttt{REQUEST\_INSTALL\_PACKAGES} declarations
predominantly to embedded advertising and analytics
SDKs~\cite{b4,b15}. Our manual-validation sample contained no
application declaring this permission, so this attribution remains
untested for our corpus. Android's manifest merger supports the \texttt{tools:node="remove"}
directive, applied to a specific \texttt{<uses-permission>} element, to suppress an SDK-injected permission without removing the SDK itself, a documented Android build feature.

Interpreted through Nissenbaum's contextual integrity
framework~\cite{b29}, these declarations represent a potential
mismatch between the context of information disclosure (matchmaking)
and the capabilities made available to embedded SDKs and third
parties. Users who disclose personal data to a dating service may
not expect that disclosure to extend to all device accounts via
\texttt{GET\_ACCOUNTS}, or to enable background audio capture via
\texttt{RECORD\_AUDIO} in the absence of an evident call
feature~\cite{b26,b8}. Whether these capabilities are exercised in
practice was not determinable from static analysis; however, their declaration represents a potentially enabling condition for such access.

\subsection{Cryptographic and Transport Weaknesses}

The CBC/PKCS5/PKCS7 padding weakness, found in 12 applications
(9.4\%; Section~\ref{sec:results}; Vaudenay~\cite{b32}; Rizzo and
Duong~\cite{b9}), requires a reachable oracle and attacker access to
ciphertext to exploit, neither of which we confirmed for this
corpus. As documented by our manual validation
(Section~\ref{sec:validation}), this pattern appeared predominantly
in third-party library namespaces, suggesting SDK inheritance rather
than first-party cryptographic design decisions. Authenticated
encryption alternatives (e.g., AES-GCM) have been available in the
Android standard library since API level 10 and require no
additional dependencies.

A smaller subset of applications, 7 (5.5\%), declared globally
permissive cleartext traffic configurations, and 2 exhibited
insecure SSL certificate handling, distinct from the 21 applications
(16.5\%) that implement SSL certificate pinning as a defensive
measure. As noted in Section~\ref{sec:manifest}, all 7
cleartext-permitting applications target API~28 or higher, where
cleartext traffic is disabled by default, so their configuration reflects an explicit configuration rather than an unmodified platform default. Where these applications are used on untrusted or shared
networks, cleartext-enabled applications may transmit
profile data, location-linked API requests, and private
communications without transport-layer protection, though
confirming actual transmission behavior requires dynamic network
analysis beyond the scope of this study. Our findings also identify the static configurations that increase the
associated risk; runtime validation would be required to confirm
which configurations are actively exercised.

\subsection{Manifest Exposure and Local Device Attack Surface}

The exported-activity and exposed-service instances documented in
Section~\ref{sec:manifest} are reachable by co-installed
applications depending on Android version and intent configuration.
A subset are expected exports (launcher activities, validated deep
links); we did not recompute the proportion of exported components
lacking a recognizable external-facing purpose on this corpus
version, and do not report that figure here pending that analysis. Backup-enabled applications may participate in Android’s backup and restore mechanisms, although the practical exposure depends on Android version, target SDK, backup mechanism, and device behavior. 66 applications (52.0\%) in this corpus had \texttt{android:allowBackup=true}; of these, 52 (target
API~31 or higher) fall under Android's default exclusion of app data from ADB backups at that API level, while the remaining 14 do not benefit from this scoping. Given this partial scoping, disabling backup is one possible mitigation rather than a complete solution:
for applications that do not rely on backup for account recovery or migration, it is typically a low-cost configuration change worth considering alongside other controls.

\subsection{Third-Party Tracker Ecosystem and Contextual Privacy}
\label{sec:tracker-discussion}

Contrary to an initial expectation that dating applications would
uniformly embed heavy tracker integration, 94 applications in this
corpus (74.0\%) contained no MobSF-detected third-party tracker SDK;
the remaining 33 applications accounted for the corpus's tracker
presence, with a mean of 2.06 trackers per application overall.
Where trackers were present, ownership remained concentrated among a
small number of large technology companies: Google Firebase
Analytics (25 applications, 19.7\%), Google AdMob (20, 15.7\%), and
Facebook Login (18, 14.2\%) were the most frequently deployed.
Facebook Login's presence indicates an authentication option the
user actively chooses, distinct from behavioral-tracking SDKs; we do
not treat the two as equivalent.

Attribution SDKs (AppsFlyer, 10 applications; Adjust, 7) link app
installs to advertising campaigns via device identifiers, typically
without any user-facing interface. For someone using an
LGBTQIA+-focused app, the install event itself could carry an
inference about sexual orientation to a marketing platform, though
static analysis cannot confirm that such an inference is made or
acted on.

The tracker--permission association (Section~\ref{sec:cooccurrence})
runs counter to a shared-SDK-driven-cause explanation: applications
with more trackers declared \emph{fewer} dangerous-level permissions
($\rho = -0.281$, $p = 0.001$), not more. This means auditing and
reducing third-party SDK dependencies cannot be assumed to reduce
both tracker density and permission footprint simultaneously in
this corpus; the two risk dimensions instead appear to vary
independently, or possibly inversely, and likely require separate
remediation strategies rather than a single combined intervention.

\subsection{Corpus Verification as a Finding in Itself}
Corpus construction surfaced a specific failure mode in Android
measurement studies relying on third-party APK repositories: files
retrieved through an installer application can be misattributed to
the target application unless package identity is independently
verified against each application's official storefront listing.
In this study, that misattribution inflated several corpus-wide
statistics and reversed the sign of the tracker--permission
correlation reported in Section~\ref{sec:cooccurrence}, requiring
binary-level hash deduplication and individual Google Play
verification to correct. We report this as a caution to future
studies: corpus statistics from repository metadata alone should be
treated as provisional until independently verified, particularly
where they feed correlational claims.

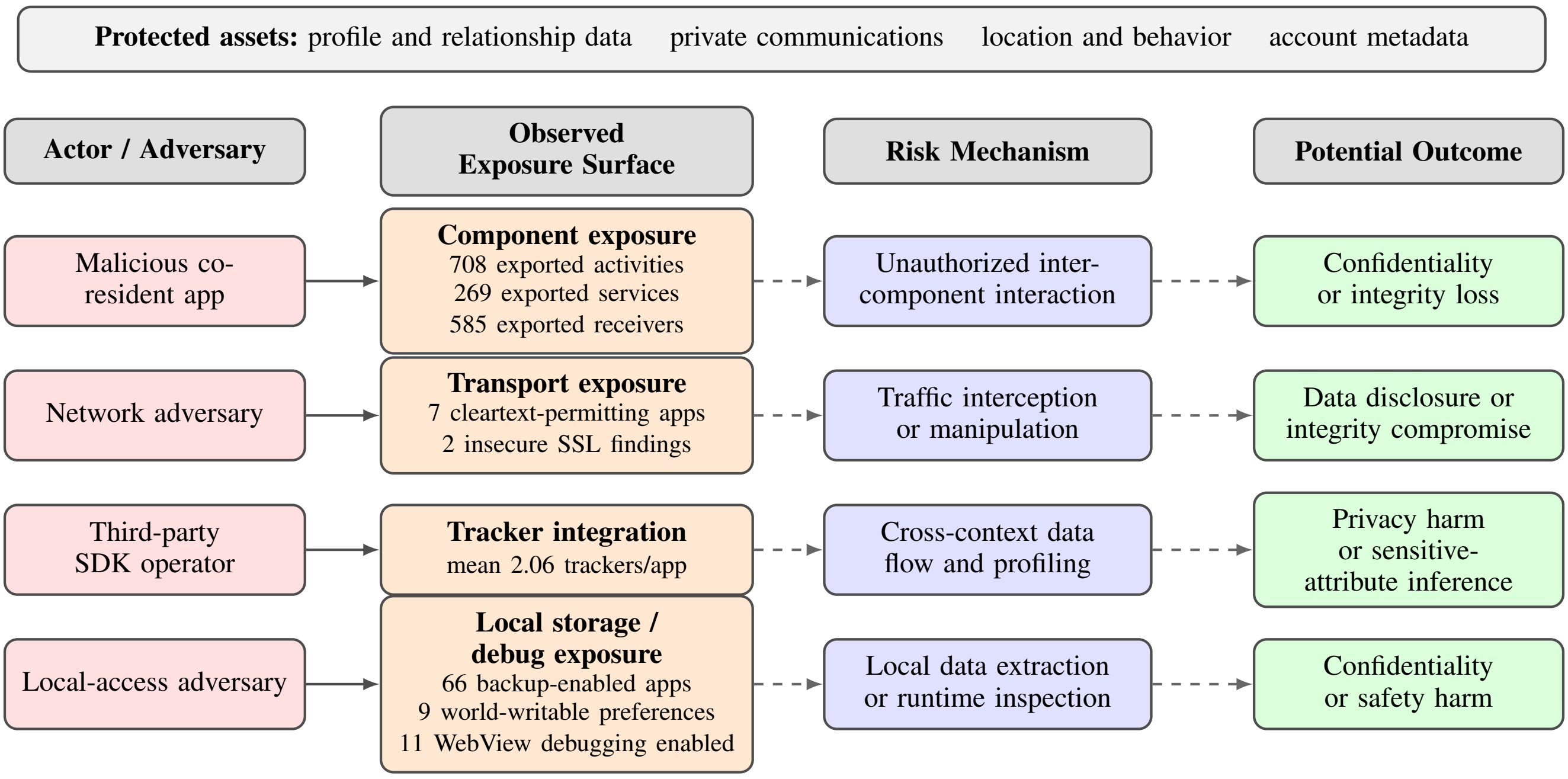
\begin{figure*}[t]
\centering
\begin{tikzpicture}[
  >=latex,
  font=\small,
  basenode/.style={
    rectangle, rounded corners=4pt, draw=black!70,
    thick, align=center, inner sep=5pt, minimum height=1.0cm
  },
  hdr/.style={
    basenode, fill=gray!25, font=\bfseries\small,
    minimum height=0.72cm
  },
  actor/.style={
    basenode, fill=red!12, text width=3.0cm
  },
  surf/.style={
    basenode, fill=orange!18, text width=3.8cm
  },
  mech/.style={
    basenode, fill=blue!12, text width=3.3cm
  },
  outc/.style={
    basenode, fill=green!14, text width=3.1cm
  },
  context/.style={
    basenode, fill=gray!10, text width=16.7cm,
    minimum height=0.72cm
  },
  sa/.style={-latex, thick, black!70},
  da/.style={-latex, thick, dashed, black!60}
]

\node[context] (ctx) at (7.0,1.25) {
  \textbf{Protected assets:}
  profile and relationship data \quad
  private communications \quad
  location and behavior \quad
  account metadata
};

\node[hdr, text width=3.0cm] (h1) at (0,0)
  {Actor / Adversary};

\node[hdr, text width=3.8cm] (h2) at (4.6,0)
  {Observed Exposure Surface};

\node[hdr, text width=3.3cm] (h3) at (9.3,0)
  {Risk Mechanism};

\node[hdr, text width=3.1cm] (h4) at (14.0,0)
  {Potential Outcome};

\node[actor] (t1) at (0,-1.45) {
  Malicious co-resident app
};

\node[surf] (s1) at (4.6,-1.45) {
  \textbf{Component exposure}\\
  {\footnotesize
  708 exported activities\\
  269 exported services\\
  585 exported receivers}
};

\node[mech] (m1) at (9.3,-1.45) {
  Unauthorized inter-component interaction
};

\node[outc] (o1) at (14.0,-1.45) {
  Confidentiality or integrity loss
};

\node[actor] (t2) at (0,-2.95) {
  Network adversary
};

\node[surf] (s2) at (4.6,-2.95) {
  \textbf{Transport exposure}\\
  {\footnotesize
  7 cleartext-permitting apps\\
  2 insecure SSL findings}
};

\node[mech] (m2) at (9.3,-2.95) {
  Traffic interception or manipulation
};

\node[outc] (o2) at (14.0,-2.95) {
  Data disclosure or integrity compromise
};

\node[actor] (t3) at (0,-4.45) {
  Third-party SDK operator
};

\node[surf] (s3) at (4.6,-4.45) {
  \textbf{Tracker integration}\\
  {\footnotesize
  mean 2.06 trackers/app}
};

\node[mech] (m3) at (9.3,-4.45) {
  Cross-context data flow and profiling
};

\node[outc] (o3) at (14.0,-4.45) {
  Privacy harm or sensitive-attribute inference
};

\node[actor] (t4) at (0,-5.95) {
  Local-access adversary
};

\node[surf] (s4) at (4.6,-5.95) {
  \textbf{Local storage / debug exposure}\\
  {\footnotesize
  66 backup-enabled apps\\
  9 world-writable preferences\\
  11 WebView debugging enabled}
};

\node[mech] (m4) at (9.3,-5.95) {
  Local data extraction or runtime inspection
};

\node[outc] (o4) at (14.0,-5.95) {
  Confidentiality or safety harm
};

\draw[sa] (t1.east) -- (s1.west);
\draw[da] (s1.east) -- (m1.west);
\draw[da] (m1.east) -- (o1.west);

\draw[sa] (t2.east) -- (s2.west);
\draw[da] (s2.east) -- (m2.west);
\draw[da] (m2.east) -- (o2.west);

\draw[sa] (t3.east) -- (s3.west);
\draw[da] (s3.east) -- (m3.west);
\draw[da] (m3.east) -- (o3.west);

\draw[sa] (t4.east) -- (s4.west);
\draw[da] (s4.east) -- (m4.west);
\draw[da] (m4.east) -- (o4.west);

\end{tikzpicture}

\caption{\normalsize Threat Model for the Dating App Ecosystem.}
\label{fig:threat}
\end{figure*}

\section{Threat Model}
\label{sec:Threat}

Fig.~\ref{fig:threat} presents an evidence-informed threat model that
maps four observed exposure surfaces to plausible adversary capabilities,
risk mechanisms, and security, privacy, or safety outcomes. The protected
assets include profile and relationship data, private communications,
location and behavioral information, and account metadata. We consider
four actor classes derived from the attack surfaces identified in our
corpus. A malicious co-resident application may interact with exported
activities or services through Android inter-component communication. A
network adversary may exploit cleartext-permitting or insecure SSL
configurations to intercept or manipulate traffic. Third-party SDK operators may have the technical capability to receive data through embedded tracker functionality, creating a potential cross-context data-flow and profiling pathway. Finally, a local-access adversary with physical, debugging, or backup access may potentially inspect or extract application data where the corresponding configuration and access conditions permit.

The model distinguishes measured exposure surfaces from their potential
risk mechanisms. Component and transport exposures may enable
unauthorized interaction or traffic interception, while tracker and
local-access configurations may create potential data-flow or extraction
pathways. These pathways may affect confidentiality, integrity, privacy,
or safety, but were not empirically validated at runtime~\cite{b13,b27}.

\subsection{Developer Remediation Priorities}

Our findings indicate that permission exposure and third-party SDK
integration require separate engineering controls. Applications with
higher tracker counts did not declare more dangerous permissions
(Section~\ref{sec:cooccurrence}), so reducing SDK dependencies cannot be
assumed to reduce the permission footprint. Developers should therefore
audit both the SDK dependency graph and the merged application manifest.
Permissions introduced by library manifests should be reviewed against application functionality and, when unnecessary, removed through manifest-merging controls such as \texttt{tools:node="remove"}.
Third-party SDKs should be assessed independently for necessity, data access, and continued inclusion.

The configuration findings also identify concrete remediation points.
Developers should define explicit backup policies for sensitive data and
exclude or disable backup where recovery or migration requirements do
not justify retaining that data. Applications using CBC with PKCS5 or
PKCS7 padding for sensitive data should migrate to authenticated
encryption such as
\texttt{Cipher.getInstance("AES/GCM/NoPadding")} where appropriate.
Exported activities and services should be reviewed individually:
components that do not require external invocation should use
\texttt{android:exported=false}, while externally accessible components
should enforce appropriate permission and input-validation controls.
Production builds should also disable WebView debugging unless explicitly
required. These controls reduce component, local-storage,
transport, and debugging exposure at the points where our analysis
identified recurring weaknesses.

\subsection{Platform Review and Governance}

Our findings motivate a risk-sensitive review model for applications
that process contextually intimate data. Dating applications routinely
handle location, relationship intent, sexual orientation, and private
communications, making the consequences of unnecessary privilege or
third-party data access potentially more severe than the same technical
configuration in a less sensitive context. However, our cross-study
comparisons do not establish that dating applications contain more
permissions, trackers, or security weaknesses than other application
categories because the underlying samples and analysis pipelines differ. Thus, we view heightened platform review as a governance direction
rather than a category-level security conclusion. Review could combine
permission justification with SDK inventory inspection and static
configuration checks for exported components, backup behavior, cleartext
traffic, SSL handling, cryptographic misuse, and production debugging.
For high-sensitivity applications, these checks could be evaluated
against declared user-facing functionality and disclosed third-party
data practices rather than treated as isolated manifest properties. A
matched corpus analyzed through the same pipeline is needed to determine
which patterns are specific to dating applications and which reflect the
broader Android ecosystem.

\subsection{Measurement Interpretation and Validation}

Our threat model also clarifies how the different classes of findings
should be interpreted technically. Permission declarations represent
available platform capabilities, while exported components define
potential inter-component entry points. Cryptographic and storage
findings characterize implementation choices, and tracker detections
identify embedded third-party dependencies with potential access to
application or device data. These signals therefore operate at different
layers of the Android stack and should not be collapsed into a single
notion of vulnerability or application risk. Our findings show that security posture in dating
applications is distributed across multiple control layers rather than
captured by any single metric. Manifest declarations govern privilege
and component exposure, code-level findings reflect implementation
choices, and third-party SDKs introduce additional dependencies and data
flows. Android platform semantics further shape these controls through
\texttt{targetSdkVersion}, component export rules, scoped storage, and
backup behavior. We therefore interpret the corpus as a set of
interacting security surfaces whose combined configuration contributes to the effective attack surface of each application.
\section{Limitations and Future Work}
\label{sec:limitations}
We designed this study to characterize statically observable security and privacy properties across widely deployed Android dating applications, which defines the scope of our conclusions. Because we rely on static analysis, we cannot determine whether flagged configurations are exercised or exploitable at runtime, or establish whether legacy or deprecated declarations remain active under each application's \texttt{targetSdkVersion}. We also collected APKs from third-party repositories and, although we applied SHA-256 verification and repackaging checks, we cannot establish byte-for-byte equivalence with officially distributed releases without signing-certificate verification. Our one-million-download threshold further limits the findings to widely deployed Android dating applications and may exclude niche or community-specific platforms, while iOS implementations and server-side security practices remain outside our scope. Future work will distinguish SDK-contributed from first-party permissions, incorporate dynamic and longitudinal analysis, compare Android and iOS implementations, and examine how users understand and expect the data flows identified in this study~\cite{b26,b5,b35}.

\section{Ethical Considerations}
\label{sec:ethics}
We collected no human-subject data and did not execute any application using a real user account; all analyses were performed statically on publicly distributed APK files. Because security findings can nonetheless affect identifiable developers and platforms, we adopted a coordinated disclosure process. We notified the developers of all 127 applications on 18~March 2026 and provided a 90-day disclosure window, which closed on 16~June 2026. As of August~2026, 32 developers had acknowledged the notification. We did not independently verify whether the reported configurations were subsequently remediated. To reduce unnecessary reputational risk during review, we withhold application identities from the manuscript and keep the replication artifact access-restricted. We intend to release the artifact publicly upon publication.
\section{Conclusion}
We analyzed $127$ Android dating applications to characterize security and privacy weaknesses across permissions, manifest configuration, cryptographic implementation, and third-party SDK integration. The results show that these dimensions capture distinct forms of risk rather than a single security posture. Applications with higher tracker counts declared fewer dangerous permissions ($\rho=-0.281$, $p=0.001$), challenging a simple shared SDK explanation and motivating separate analysis of permission exposure and tracker integration. Beyond these aggregate findings, $91$ applications declared \texttt{RECORD\_AUDIO} and $25$ declared \texttt{SYSTEM\_ALERT\_WINDOW}. At the implementation level, $11$ enabled remote WebView debugging, $9$ used world-writable \texttt{SharedPreferences}, and $4$ retained active debug configurations in production builds. As a defensive control, $21$ applications implemented SSL certificate pinning. Our threat model maps these measured attack surfaces to adversary capabilities and concrete risk mechanisms, including unauthorized component access, local data extraction, network interception, profiling, and sensitive-attribute inference. These findings frame dating-app security as a systems problem requiring component-level attribution, runtime validation, longitudinal analysis, stronger platform controls, and user-centered evaluation of whether technically enabled data flows remain consistent with expectations in the dating context.
\section*{Acknowledgment}
We would like to thank Google for partially supporting this work and the Data Agency and Security (DAS) Lab at George Mason University (GMU) for its support. The opinions expressed are solely those of the authors.

\bibliographystyle{IEEEtran}
\bibliography{references}

\end{document}